\documentclass[aps,prc,reprint,amsmath,amssymb,floatfix]{revtex4-2}
\ifdefined\pdfminorversion\pdfminorversion=7\relax\fi
\usepackage[T1]{fontenc}
\usepackage{txfonts}
\usepackage{microtype}
\usepackage{bm,graphicx,booktabs}
\usepackage[colorlinks=true,linkcolor=blue,citecolor=blue,urlcolor=blue]{hyperref}
\hypersetup{pdftitle={Microscopic three-dimensional dynamical study of 252Cf spontaneous fission: Fragment yield and total kinetic energy distributions},pdfauthor={Minghui Zhou, Zeyu Li, Zhipan Li}}
\begin{document}
\renewcommand{\bottomfraction}{.9}
\renewcommand{\topfraction}{.94}
\renewcommand{\dbltopfraction}{.94}
\renewcommand{\textfraction}{.05}
\renewcommand{\floatpagefraction}{.82}
\setlength{\abovecaptionskip}{4pt}
\title{Microscopic three-dimensional dynamical study of \texorpdfstring{$^{252}$Cf spontaneous fission:\\}{252Cf spontaneous fission: }Fragment yield and total kinetic energy distributions}
\author{Minghui Zhou}
\author{Zeyu Li}
\email{lizy_email@163.com}
\author{Zhipan Li}
\email{zpliphy@swu.edu.cn}
\affiliation{School of Physical Science and Technology, Southwest University, Chongqing 400715, China}

\begin{abstract}
Understanding how multidimensional quantum tunneling, collective dynamics, and nascent-fragment structure jointly determine fragment yields and total kinetic energy (TKE) distributions remains a central problem in spontaneous fission. We investigate the spontaneous fission of $^{252}$Cf within covariant density functional theory in three Fourier shape coordinates. Collective motion beyond the outer turning surface is described by the time-dependent generator coordinate equation in the Gaussian overlap approximation with a source term weighted by multidimensional Wentzel--Kramers--Brillouin penetrabilities. Reflection asymmetry develops mainly during tunneling through the outer barrier. The collective wave packet then spreads across the wide asymmetric fission valley and populates a broad range of mass divisions and scission elongations. From the resulting scission flux, the fragment yields are obtained with particle-number projection, and the TKE distributions are estimated from the scission Coulomb energies of projected proton densities. The calculated peak position and width of the primary light-fragment mass distribution, odd-even charge staggering, and post-neutron isotopic trends agree well with the experimental data. The calculated mean Coulomb energy is $186.97$~MeV and the standard deviation is $10.77$~MeV, close to the measured TKE values of $184.16$ and $10.85$~MeV. At the dominant $108/144$ mass division, the calculated energy standard deviation is $8.22$~MeV, close to the experimental value of $8.84$~MeV, and it decreases only to $8.11$~MeV when restricted to $^{108}\mathrm{Mo}+{}^{144}\mathrm{Ba}$. Within this pair, $^{108}$Mo is soft against quadrupole deformation and shows large variations in elongation, which significantly change the charge-center separation and contribute substantially to the broad Coulomb-energy distribution. By contrast, deformed shell gaps at $N=88$ and $Z=56$ stabilize $^{144}$Ba, which maintains a pronounced octupole deformation at both high and low energies.
\end{abstract}
\maketitle
\section{Introduction}
\label{sec:intro}

Spontaneous fission is one of the primary decay modes limiting the stability of heavy and superheavy nuclei and provides a setting for studying multidimensional quantum tunneling and large-amplitude collective motion~\cite{Schunck2016,Schunck2022}. Although most even-even actinides have nearly reflection-symmetric ground states, their spontaneous fission often gives rise to two pronounced mass peaks corresponding to asymmetric fragment splits. Measurements on several spontaneously fissioning nuclei have provided extensive data on fragment mass and charge yields~\cite{Gook2014,AlAdili2020,Mariolopoulos1981}, independent isotopic yields after prompt neutron emission~\cite{TerAkopian1997,Musangu2020,Waschitz2023}, and the mass dependence of the mean and width of the total kinetic energy (TKE) distribution~\cite{Gook2014,Henschel1981,AlAdili2020}. A central challenge in fission theory is to understand, within a unified microscopic framework, how sub-barrier tunneling, collective motion beyond the outer turning surface, and nascent-fragment structure influence these observables.

A microscopic description of spontaneous fission must couple sub-barrier tunneling to the quantum dynamics beyond the outer turning surface. Because tunneling penetrabilities vary by many orders of magnitude across different fission paths, they strongly affect the relative weights of configurations on the outer turning surface~\cite{Sadhukhan2013}. Semiclassical Langevin trajectories launched from these exit points have been widely applied to actinide spontaneous fission~\cite{Sadhukhan2016,Sadhukhan2017,Chen2026SF,Pomorski2024}, but the resulting mass and charge yields are sensitive to the assumed dissipation, and the trajectories do not account for quantum coherence. The time-dependent generator coordinate method (TDGCM) describes collective motion quantum mechanically. Exact one-dimensional TDGCM has recently been applied to spontaneous-fission half-lives~\cite{Lau2026}, while multidimensional TDGCM in the Gaussian overlap approximation (TDGCM+GOA) yields fragment distributions directly from the probability flux through the scission surface~\cite{Zdeb2017}. For $^{252}$Cf, the fragment mass distribution has been calculated in a two-dimensional space of quadrupole and octupole deformations~\cite{Zdeb2017}. Static three-dimensional studies that incorporate hexadecapole or neck-related coordinates demonstrate that competing fission valleys and distinct compact or elongated prescission shapes coexist at large elongations~\cite{Zdeb2021,Lay2024}, directly governing the fragment kinetic energies~\cite{Hulet1986,Tanimura2017}. These findings motivate studying quantum dynamics beyond the barrier in a higher-dimensional collective space while accounting for the penetrabilities of different tunneling paths.

In the spontaneous fission of $^{252}$Cf, the TKE distribution remains broad even at a fixed mass division~\cite{Gook2014,Henschel1981,AlAdili2020}. The mass-yield peak ($A_L=108$) is well separated from the peak of the mean TKE ($A_L\approx 120$). At a given mass division, energy fluctuations can stem both from the mixing of different charge divisions~\cite{Wang2017Cf} and from variations in the scission elongation of a single nuclide pair. Scission-point and microscopic studies have established that shell effects and pairing correlations strongly shape fragment formation~\cite{Wilkins1976,Kaldiani2021}. In particular, octupole-deformed shell closures near $Z=52\text{--}56$ stabilize pear-shaped heavy fragments~\cite{Scamps2018}, while large-deformation softness in neutron-rich light fragments lowers the energy cost of stretched scission shapes~\cite{Chen2026Th}. Combining collective dynamics with particle-number projection allows us to distinguish the effects of charge-division mixing from those of shape variations within a single fragment pair on the TKE distribution.

In this work, we study the spontaneous fission of $^{252}$Cf in a three-dimensional space of Fourier shape coordinates using covariant density functional theory (CDFT). We introduce a source term weighted by multidimensional Wentzel--Kramers--Brillouin (WKB) penetrabilities into the TDGCM+GOA equation to describe collective motion from the outer turning surface to scission. We combine the probability flux through the scission surface with particle-number projection and projected proton densities to calculate fragment yields and TKE distributions. We then examine the most abundant primary fragment pair, $^{108}\mathrm{Mo}+{}^{144}\mathrm{Ba}$, to investigate how shell structure and deformation at scission influence fragment formation and kinetic energy fluctuations.

\section{Theoretical framework}
\label{sec:framework}

\subsection{Fourier shape parametrization and CDFT inputs}

\begin{figure}[!b]
\centering
\includegraphics[width=\columnwidth]{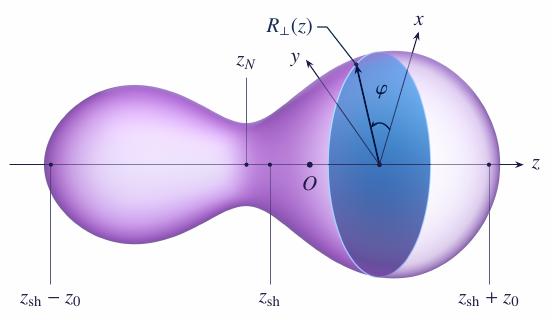}
\caption{\label{fig:fourier}Fourier shape parametrization~\cite{Li2025Fourier}. $O$ is the center of mass, and $z_{\rm sh}$ and $z_N$ locate the axial midpoint and the neck, respectively.}
\end{figure}

The Fourier shape parametrization describes the large deformations encountered in nuclear fission with only a few expansion terms~\cite{Schmitt2017,Pomorski2021}. Our previous CDFT study of $^{226}$Th fission showed that three Fourier collective coordinates suffice to describe nuclear elongation, reflection asymmetry, and neck shape~\cite{Li2025Fourier}. For the axially symmetric nuclear surface shown in Fig.~\ref{fig:fourier}, the squared transverse radius $R_\perp^2(z)$ can be expanded as
\begin{align}
 \frac{R_\perp^2(z)}{R_0^2}=\sum_{n=1}^{\infty}\big\{
 &a_{2n}\cos[(2n-1)u]\nonumber\\
 &+a_{2n+1}\sin(2nu)\big\},
\end{align}
where $u=\pi(z-z_{\rm sh})/(2z_0)$, $R_0$ is the radius of the equal-volume sphere, $2z_0$ is the total axial length, and $z_{\rm sh}$ places the center of mass at the origin. The coefficients $a_i$ are determined from the expectation values of the corresponding Fourier shape operators~\cite{Li2025Fourier}, from which the three collective coordinates $\bm q=(q_2,q_3,q_4)$ are defined as
\begin{align}
 q_2&=a_2^{(0)}/a_2-a_2/a_2^{(0)},\qquad q_3=a_3,\nonumber\\
 q_4&=a_4+\sqrt{(q_2/9)^2+[a_4^{(0)}]^2}.
 \label{eq:fourier}
\end{align}
Here $q_2$ measures overall elongation, $q_3$ characterizes reflection asymmetry, and $q_4$ controls the $\cos(3u)$ axial contour—and hence the neck thickness and fragment compactness—at large elongations~\cite{Li2025Fourier}. The spherical reference constants for the diffuse nuclear density are $a_2^{(0)}=0.9866$ and $a_4^{(0)}=5.6\times10^{-5}$.

The microscopic potential energy surface (PES) and collective mass tensor are generated via constrained CDFT calculations using the PC-PK1 point-coupling functional~\cite{Zhao2010}. Dirac spinors are expanded in a two-center harmonic-oscillator basis~\cite{Li2024TCHO} truncated at $N_f=20$ major shells. Pairing correlations are treated in the BCS approximation with a zero-range pairing force of strengths $309$ and $349$~MeV\,fm$^3$ for neutrons and protons, respectively.

\subsection{Multidimensional quantum tunneling}
\label{sec:tunneling}

In the sub-barrier region, the collective mass tensor $\mathcal B$ projected onto a path $\mathcal L$ parametrized by arc length $s$ defines the effective collective mass
\begin{equation}
 \mathcal M_{\rm eff}(s)=
 \sum_{i,j=2}^4\mathcal B_{ij}(\bm q(s))
 \frac{dq_i}{ds}\frac{dq_j}{ds}.
 \label{eq:meff}
\end{equation}
The tunneling energy $E_0$ is set to $1$~MeV above the first minimum. For each exit configuration $\alpha$ on the outer turning surface $V(\bm q)=E_0$, the minimal WKB action is determined over all trajectories connecting the inner turning surface to $\alpha$~\cite{Sadhukhan2013,Sadhukhan2016},
\begin{equation}
 S_\alpha=\min_{\mathcal L\to\alpha}
 \int_{\mathcal L}ds\,\sqrt{2\mathcal M_{\rm eff}(s)
 [V(\bm q(s))-E_0]_+},
 \label{eq:action}
\end{equation}
with $[x]_+=\max(x,0)$. The corresponding WKB penetrability $T_\alpha$ determines the relative exit weight $p_\alpha$ on the outer turning surface~\cite{Kemble1935,Sadhukhan2016},
\begin{equation}
 p_\alpha=\frac{T_\alpha}{\sum_\beta T_\beta},
 \qquad T_\alpha=\frac{1}{1+\exp(2S_\alpha/\hbar)}.
 \label{eq:exit}
\end{equation}

\subsection{Source-driven collective dynamics}
\label{sec:tdgcm}

To couple the sub-barrier WKB tunneling of Sec.~\ref{sec:tunneling} to collective evolution beyond the outer turning surface, we represent the continuous tunneling leakage across the outer turning surface as a quantum source $\mathcal S(\bm q,t)=\sum_j\mathcal S_j(\bm q,t)$~\cite{Kramer2002Source}. We map the WKB exit weights $p_\alpha$ onto discrete exit locations $j$ and renormalize them to obtain $\mathcal P_j$. Each source generates a local outgoing plane wave at energy $E_0$,
\begin{equation}
 \mathcal S_j(\bm q,t)\propto\sqrt{\mathcal P_j}\,
 e^{i k_j(q_2-q_{2,j})-i E_0t/\hbar},
 \label{eq:source}
\end{equation}
where $q_{2,j}$ marks the first classically allowed mesh point at exit $j$. We assume that the sources are in phase at their starting points. The WKB penetrabilities set the relative source weights, while the net flux across the outer turning surface follows from the evolution of the collective wave function. Numerically, each source acts over three consecutive grid points along increasing $q_2$, with $k_j$ fixed by the outgoing branch of the fourth-order finite-difference dispersion relation using the local $V$ and $(\mathcal B^{-1})_{22}$. The overall source amplitude cancels upon yield normalization.

Driven by this tunneling source, the collective wave function $g(\bm q,t)$ evolves according to the source-driven TDGCM+GOA collective Schr\"odinger equation~\cite{Goutte2005,Verriere2020,Li2025Fourier,Chen2026Th},
\begin{equation}
 i\hbar\frac{\partial g(\bm q,t)}{\partial t}
 =\hat H_{\rm eff}g(\bm q,t)+\mathcal S(\bm q,t),
 \qquad g(\bm q,0)=0,
 \label{eq:drive}
\end{equation}
where $\hat H_{\rm eff}=\hat H_{\rm coll}-iW(\bm q)$ includes an absorbing potential $W(\bm q)\geq 0$ beyond scission to suppress boundary reflections. The collective Hamiltonian is
\begin{equation}
 \hat H_{\rm coll}=-\frac{\hbar^2}{2}\sum_{i,j=2}^4
 \frac{\partial}{\partial q_i}(\mathcal B^{-1})_{ij}
 \frac{\partial}{\partial q_j}+V(\bm q).
 \label{eq:hcoll}
\end{equation}
Here $V(\bm q)$ is obtained by subtracting the vibrational zero-point energy from the CDFT total energy~\cite{Girod1979,Niksic2009,Li2025Fourier}, and $\mathcal B$ is evaluated in the perturbative cranking approximation~\cite{Baran2011,Li2025Fourier}.

The formal solution of Eq.~(\ref{eq:drive}),
\begin{equation}
 g(t)=-\frac{i}{\hbar}\int_0^t dt'\,
 e^{-i\hat H_{\rm eff}(t-t')/\hbar}\mathcal S(t'),
 \label{eq:solution}
\end{equation}
is propagated with an adaptive Chebyshev expansion controlled by the equation residual~\cite{TalEzer1984,Botchev2013}. We use a mesh spacing of $(\Delta q_2,\Delta q_3,\Delta q_4)=(0.020,0.004,0.005)$, a maximum time step of $0.024$~zs, and a Chebyshev expansion tolerance of $10^{-7}$. The collective probability current~\cite{Regnier2016}
\begin{equation}
 J_\mu=\hbar\sum_{\nu=2}^4(\mathcal B^{-1})_{\mu\nu}
 {\rm Im}\!\left(g^*\frac{\partial g}{\partial q_\nu}\right)
 \label{eq:current}
\end{equation}
satisfies the continuity equation
\begin{equation}
 \partial_t |g|^2+\bm\nabla_{\!q}\cdot\bm J
 =\frac{2}{\hbar}\big[{\rm Im}(g^*\mathcal S)-W|g|^2\big].
 \label{eq:continuity}
\end{equation}

The scission surface is defined by the last retained prescission configuration along increasing $q_2$ at each $(q_3,q_4)$. In the region of strongest scission flux, the neck nucleon number $q_N$ typically lies between 2 and 3. With the outward normal oriented along fragment separation, the instantaneous flux through surface element $\Sigma_k$ and its cumulative outward component are
\begin{equation}
 I_k(t)=\int_{\Sigma_k}\bm J\cdot d\bm\Sigma,
 \qquad F_k^+=\int_{t_1}^{t_2}dt\,[I_k(t)]_+ .
 \label{eq:flux}
\end{equation}
We use the normalized spatial distribution of the outward scission flux over $40$--$50$~zs as a reference. For every successive $1$~zs interval from $13$ to $50$~zs, the total variation distance between the corresponding distribution and the reference is below $1\%$. We therefore integrate $F_k^+$ from $t_1=15$~zs to $t_2=50$~zs ($1~{\rm zs}=10^{-21}$~s).

\subsection{Particle-number projection and fragment yields}
\label{sec:projection}

For each scission configuration $b$, the neck plane $z=z_N$ separates the two nascent fragments. We denote the light and heavy fragments by $L$ and $H$, respectively. For a selected fragment $f$, simultaneous projection of $|\Phi_b\rangle$ onto the total particle number $M$ and the fragment particle number $m$ gives the probability of finding $m$ neutrons or protons in $f$~\cite{Verriere2019,Verriere2021}:
\begin{equation}
 P_b(m|M)=
 \frac{\langle\Phi_b|\hat P_M\hat P_m^f|\Phi_b\rangle}
 {\langle\Phi_b|\hat P_M|\Phi_b\rangle},
 \label{eq:projection}
\end{equation}
where $\hat P_m^f=(2\pi)^{-1}\int_0^{2\pi}d\theta\,e^{i\theta(\hat M_f-m)}$ and $\hat P_M$ is the total particle-number projector. For the product of neutron and proton BCS states in $^{252}$Cf, the joint probability that fragment $f$ has mass number $A$ and proton number $Z$ is
\begin{equation}
 P_b(A,Z)=P_b^{(n)}(A-Z|154)P_b^{(p)}(Z|98).
 \label{eq:paz}
\end{equation}

Interpolating $P_b(A,Z)$ bilinearly in $(q_3,q_4)$ with weights $C_{kb}$ at surface element $\Sigma_k$ determines the local fragment distribution $P_k(A,Z)$ and the normalized dynamical weight $\omega_b$ of each scission configuration:
\begin{align}
 P_k(A,Z)&=\sum_b C_{kb}P_b(A,Z),\nonumber\\
 w_b&=\sum_k C_{kb}F_k^+,\qquad
 \omega_b=\frac{w_b}{\sum_{b'}w_{b'}} .
 \label{eq:pop}
\end{align}
Summing over both complementary fragments gives the primary yields normalized to 200 per 100 fissions,
\begin{align}
 Y(A,Z)=100\sum_b\omega_b\big[&P_b(A,Z)\nonumber\\
 &+P_b(252-A,98-Z)\big],
 \label{eq:yield}
\end{align}
equivalently denoted $Y(N,Z)$ with $N=A-Z$.

To compare with evaluated independent yields (after prompt neutron emission and before $\beta$ decay), we fold $Y(A_0,Z)$ with a prompt neutron multiplicity distribution $P(\nu|A_0)$~\cite{Terranova2016,VerriereMumpower2021}:
\begin{equation}
 Y_{\rm post}(N,Z)=\sum_\nu Y(A_0,Z)P(\nu|A_0),
 \quad A_0=N+Z+\nu .
 \label{eq:postyield}
\end{equation}
Here $P(\nu|A_0)$ takes the maximum-entropy form~\cite{Jaynes1957}
\begin{equation}
 P(\nu|A_0)=
 \frac{\exp(\lambda_1\nu+\lambda_2\nu^2)}
 {\sum_j\exp(\lambda_1j+\lambda_2j^2)},
 \label{eq:nuentropy}
\end{equation}
whose multipliers $\lambda_1$ and $\lambda_2$ are constrained by the measured neutron-multiplicity means and variances~\cite{Dushin2004,Otuka2014} (interpolated linearly between measured masses and held constant at the endpoints).

\subsection{Projected Coulomb energy at scission}
\label{sec:coulomb}

Following Ref.~\cite{Li2026TKE}, we evaluate the projected proton density of scission configuration $b$ for a given charge $Z$ of fragment $f$,
\begin{equation}
 \rho_{bZ}(\bm r)=
 \frac{\langle\Phi_b^{(p)}|\hat\rho_p(\bm r)\hat P_{98}
 \hat P_Z^f|\Phi_b^{(p)}\rangle}
 {\langle\Phi_b^{(p)}|\hat P_{98}\hat P_Z^f|\Phi_b^{(p)}\rangle}.
 \label{eq:rho}
\end{equation}
Factorizing the two-body density across the neck yields the direct interfragment Coulomb energy at scission,
\begin{equation}
 E_{C,b}(Z)=e^2\int_L d^3r\int_H d^3r'\,
 \frac{\rho_{bZ}(\bm r)\rho_{bZ}(\bm r')}{|\bm r-\bm r'|},
 \label{eq:coul}
\end{equation}
which is evaluated efficiently without singularity by expanding the azimuthally averaged Coulomb kernel into Bessel integrals $\int_0^\infty d\kappa\,J_0(\kappa r_\perp)J_0(\kappa r'_\perp)e^{-\kappa|z-z'|}$, separating the spatial integrals of the light and heavy fragments at each $\kappa$.

Retaining charge channels with $P_b^{(p)}(Z|98)\geq 10^{-6}$, the channel-averaged Coulomb energy at surface element $\Sigma_k$ is
\begin{equation}
 E_{C,k}(Z)=
 \frac{\sum_b C_{kb}P_b^{(p)}(Z|98) E_{C,b}(Z)}
 {\sum_b C_{kb}P_b^{(p)}(Z|98)} .
 \label{eq:ecint}
\end{equation}
Accounting for both fragments gives the joint mass-energy distribution
\begin{align}
 Y(A,E)={}&\mathcal C\sum_{k,Z}F_k^+
 \delta\big(E-E_{C,k}(Z)\big)\nonumber\\
 &\times\big[P_k(A,Z)+P_k(252-A,Z)\big],
 \label{eq:yac}
\end{align}
where $Z$ denotes the charge of fragment $f$ in both terms and $\mathcal C$ normalizes the total yield to 200. Throughout this work, the direct Coulomb energy $E_C$ at scission serves as our microscopic estimate of the fragment TKE, neglecting the prescission collective kinetic energy.

\section{Results and discussion}
\label{sec:results}

\subsection{Potential energy surface, quantum tunneling, and collective probability flow}
\label{sec:macro_flow}

\begin{figure}[!tbp]
\centering
\includegraphics[width=\columnwidth]{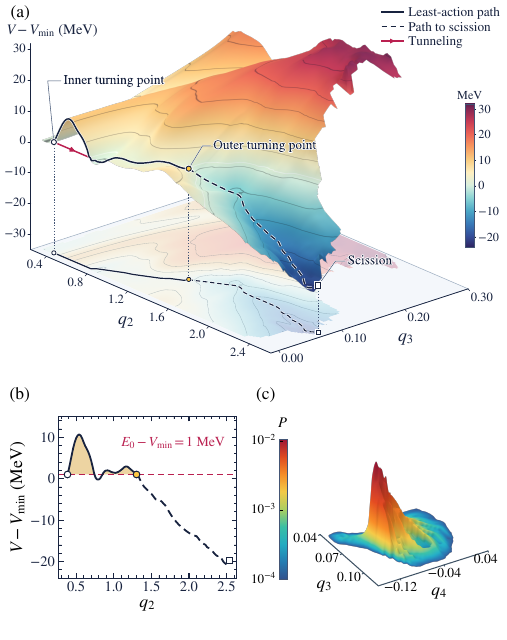}
\caption{\label{fig:path}(a) Three-dimensional PES of $^{252}$Cf on the section $q_4=q_4^{\rm ref}(q_2)$ relative to the first minimum $V_{\min}$ (contours spaced by $5$~MeV; $V=E_0$ in white). The solid and dashed curves trace the least-action tunneling path and a representative descent to scission, respectively, with the red arrow indicating tunneling across the inner barrier. (b) Potential energy along the path, with classically forbidden regions shaded. (c) WKB exit probability $P(q_3,q_4)$ on the outer turning surface for $P\geq 10^{-4}$ (height linear, color logarithmic).}
\end{figure}

\looseness=1
Figure~\ref{fig:path}(a) shows the three-dimensional PES and least-action tunneling path of $^{252}$Cf. Starting from the nearly reflection-symmetric first minimum, the path crosses an inner barrier of height $10.65$~MeV into a superdeformed, reflection-symmetric second minimum lying $0.73$~MeV below the first minimum [Fig.~\ref{fig:path}(b)]. Reflection asymmetry develops mainly while penetrating the outer barrier. Along the least-action path, $q_3$ increases from about $0.015$ upon entering the outer barrier to $0.068$ at the outer turning point $(q_2,q_3,q_4)=(1.303,0.068,-0.095)$. The normalized WKB weights $p_\alpha$ on the outer turning surface give a localized exit distribution extending from the most probable point toward larger $q_4$ [Fig.~\ref{fig:path}(c)], with mean $\langle q_3\rangle=0.075$ and standard deviations $\sigma_{q_3}=0.012$ and $\sigma_{q_4}=0.031$.

\begin{figure*}[!tbp]
\centering
\includegraphics[width=.96\textwidth]{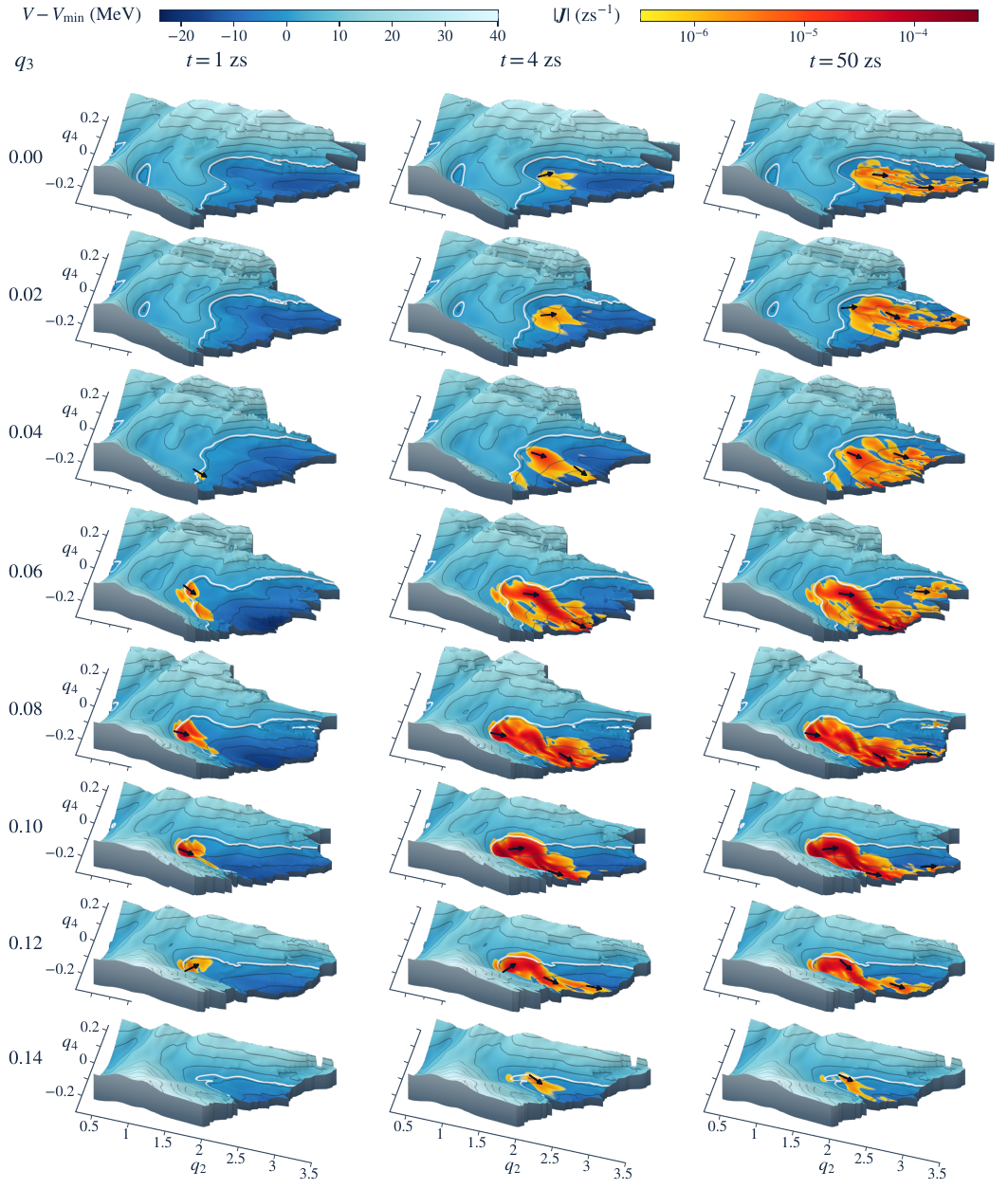}
\caption{\label{fig:slices}Snapshots of the collective probability current in $^{252}$Cf at $t=1$, $4$, and $50$~zs across fixed-$q_3$ sections of the three-dimensional PES. Surface height and blue shading show $V-V_{\min}$ with contours as in Fig.~\ref{fig:path}(a). The yellow-to-red scale represents the magnitude of the three-dimensional current $|\bm J|$, and arrows indicate its projection onto the $(q_2,q_4)$ plane.}
\end{figure*}

\looseness=1
The collective wave packet propagates rapidly down the asymmetric fission valley toward scission after emerging from the outer barrier. Figure~\ref{fig:slices} shows the three-dimensional probability current on representative $q_3$ sections at $1$, $4$, and $50$~zs after switching on the source. The current remains localized near the outer turning surface at $1$~zs. By $4$~zs, the instantaneous outward flux at scission reaches $19.6\%$ of its value at $50$~zs, when the flow across the region beyond the barrier becomes quasi-stationary. The topology of the three-dimensional PES largely guides this flow. A wide valley around $q_3=0.080$ channels the probability current directly to scission, whereas the valley shifts systematically toward negative $q_4$ at large elongations as $q_3$ increases. The collective current therefore splits on both sides of $q_4=0$ at $q_3=0.040$, whereas it flows predominantly through the negative-$q_4$ sector at $q_3=0.100$.

\begin{figure}[!htbp]
\centering
\includegraphics[width=\columnwidth]{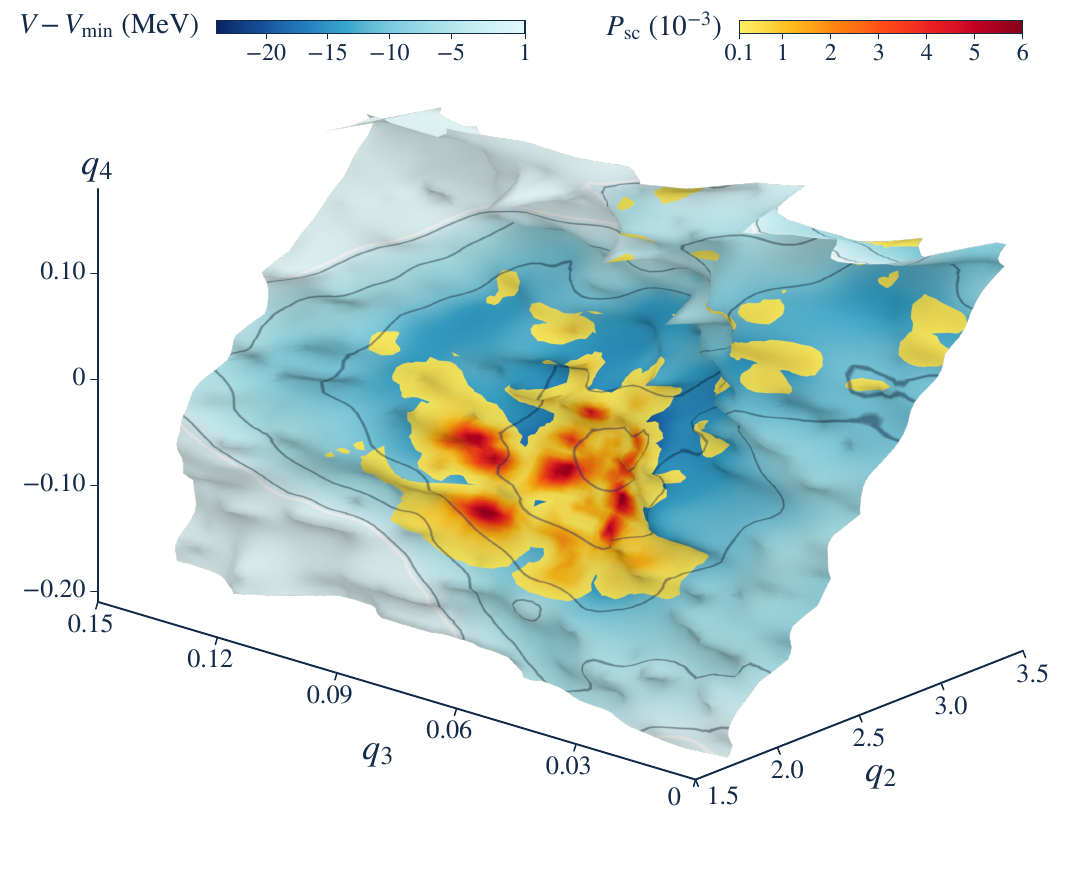}
\caption{\label{fig:flux}Scission surface of $^{252}$Cf in three-dimensional Fourier coordinate space. Blue shading displays the potential energy up to $E_0$ (white contour), while the linear yellow-to-red scale shows the normalized scission flux $P_{\rm sc}=F_k^+/\sum_j F_j^+$ integrated over $15\text{--}50$~zs across all fragment channels. For visualization only, the flux is reconstructed from wave functions interpolated along $q_3$ to a spacing of $0.002$ and then smoothed; all quantitative results use the flux integrated on the original mesh.}
\end{figure}

Figure~\ref{fig:flux} shows the potential energy and the normalized scission flux $P_{\rm sc}$ summed over all fragment channels on the scission surface. The flux is concentrated in a band at $q_3\approx 0.05\text{--}0.10$ in the asymmetric fission valley and spans a wide range of $q_2$ and $q_4$. As noted above, reflection asymmetry along the least-action path develops mainly during tunneling through the outer barrier. The mean reflection asymmetry changes only slightly between the outer turning surface and scission, from $0.075$ to $0.071$, whereas $\sigma_{q_3}$ increases from $0.012$ to $0.020$. Collective evolution beyond the barrier thus substantially broadens the shape distribution along the reflection-asymmetry coordinate. The width $\sigma_{q_4}$ increases over the same interval from $0.031$ to $0.054$. The means and standard deviations at scission are weighted by $F_k^+$. The range of scission shapes, from compact to elongated, leads to variations in the separation of the fragment charge centers and hence in the interfragment Coulomb energy.

\subsection{Global fragment yields and total kinetic energy distributions}
\label{sec:global_obs}

\begin{figure}[!tbp]
\centering
\includegraphics[width=\columnwidth]{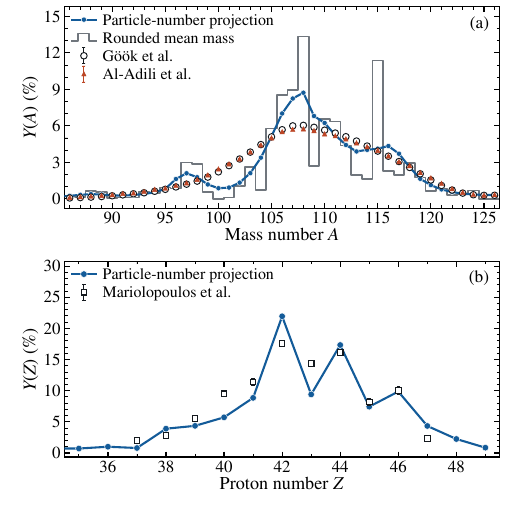}
\caption{\label{fig:primary}Primary light-fragment (a) mass and (b) charge yields in $^{252}$Cf spontaneous fission. Solid curves show the particle-number-projected results, while the histogram in (a) shows yields obtained by rounding the mean fragment mass of each scission configuration. Experimental data are taken from Refs.~\cite{Gook2014,AlAdili2020} (mass) and Ref.~\cite{Mariolopoulos1981} (charge).}
\end{figure}

Folding the scission flux with double particle-number projection yields the global primary light-fragment mass and charge distributions shown in Fig.~\ref{fig:primary}. The calculated mass distribution peaks at $A_L=108$ with an overall standard deviation of $7.20$ mass units. It reproduces both the measured peak position and overall width~\cite{Gook2014,AlAdili2020}, although the peak yield of $8.73\%$ exceeds the measured values of $6.04\%$ and $5.75\%$. In the charge distribution [Fig.~\ref{fig:primary}(b)], pairing correlations favor even-$Z$ divisions~\cite{Moller2014,Mirea2014} and qualitatively reproduce the observed odd-even staggering~\cite{Mariolopoulos1981}. In particular, Mo ($Z=42$) stands clearly above its odd-$Z$ neighbors Nb and Tc.

Scission configurations with the same reflection asymmetry $q_3$ can lead to different mass divisions. At $q_3=0.090$, for example, the mean light-fragment mass numbers are about $103$ and $107$ for $(q_2,q_4)=(2.24,-0.060)$ and $(2.20,-0.120)$, respectively. Thus, even at fixed reflection asymmetry, the elongation and neck profile influence how nucleons are shared between the fragments.

For a given scission configuration, the neutron and proton numbers of each fragment can still fluctuate. The histogram in Fig.~\ref{fig:primary}(a) assigns the entire yield of each configuration to the nearest integer value of its mean light-fragment mass number. This procedure produces a pronounced peak at $A_L=115$. Particle-number projection gives the probabilities of forming fragments of different masses from the same configuration. The yield is then distributed over neighboring masses, and the peak disappears. The similar overall widths of the two distributions indicate that the range of scission shapes largely determines the mass width, while particle-number fluctuations mainly affect the relative yields of neighboring masses.

\begin{figure}[!htbp]
\centering
\includegraphics[width=\columnwidth]{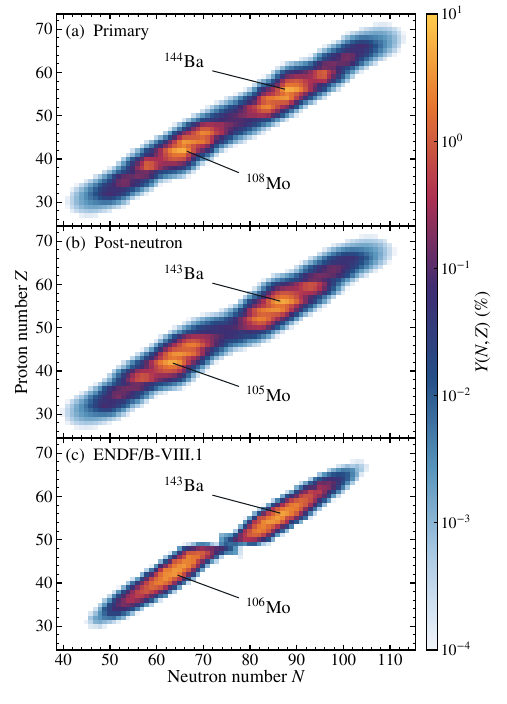}
\caption{\label{fig:nz}Calculated fragment yields $Y(N,Z)$ per 100 fissions of $^{252}$Cf (a) before and (b) after prompt neutron emission, compared with (c) ENDF/B-VIII.1 independent yields (summed over ground and isomeric states)~\cite{NNDCsfy,Nobre2026}.}
\end{figure}

Figure~\ref{fig:nz} compares the calculated nuclide yields $Y(N,Z)$ before and after prompt neutron emission with the ENDF/B-VIII.1 evaluated independent yields~\cite{NNDCsfy,Nobre2026}. Before neutron emission, the most probable fragment pair is $^{108}\mathrm{Mo}+{}^{144}\mathrm{Ba}$ [Fig.~\ref{fig:nz}(a)]. After neutron emission, the light- and heavy-fragment peaks shift to the vicinity of $^{105,106}$Mo and $^{143}$Ba, respectively [Fig.~\ref{fig:nz}(b)]. The locations of the high-yield regions agree well with the evaluation [Fig.~\ref{fig:nz}(c)].

\begin{figure}[!htbp]
\centering
\includegraphics[width=\columnwidth]{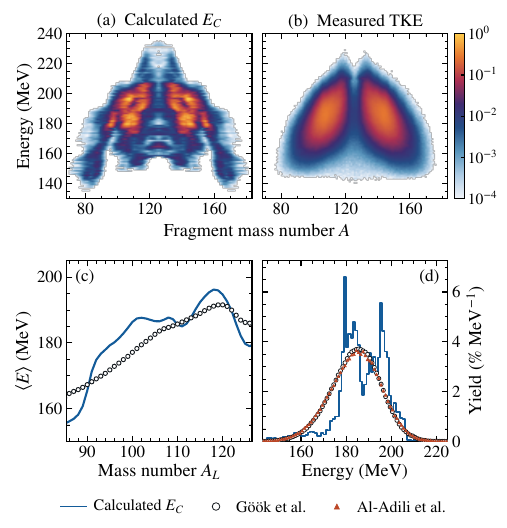}
\caption{\label{fig:kinetic}Joint distribution of primary fragment mass and (a) calculated Coulomb energy $E_C$ at scission and (b) measured TKE~\cite{Gook2014}, in yields per 100 fissions per mass unit and MeV. (c) Mean energy $\langle E\rangle$ as a function of light-fragment mass number $A_L$, compared with data from Ref.~\cite{Gook2014}. (d) Mass-integrated energy distribution (events per 100 fissions per MeV) compared with measurements from Refs.~\cite{Gook2014,AlAdili2020}.}
\end{figure}

Figure~\ref{fig:kinetic} compares the calculated direct Coulomb energy $E_C$ at scission with the measured TKE distributions~\cite{Gook2014,AlAdili2020}. The two-dimensional mass-energy distributions [Figs.~\ref{fig:kinetic}(a) and~\ref{fig:kinetic}(b)] capture the characteristic asymmetric lobes. They also reproduce the separation between the mass-yield peak at $A_L=108$ and the mean-TKE peak [Fig.~\ref{fig:kinetic}(c)], which lies at $A_L=118$ in the calculation and near $A_L\approx 120$ in the experimental data~\cite{Gook2014}. Near $A_L=118$, a larger charge product $\langle Z_LZ_H\rangle$ combined with more compact scission configurations enhances the interfragment Coulomb repulsion relative to $A_L=108$.

Figure~\ref{fig:kinetic}(d) shows the mass-integrated energy distributions. The calculated mean Coulomb energy of $186.97$~MeV exceeds the measured mean TKE of $184.16$~MeV~\cite{Gook2014} by $2.81$~MeV, while the standard deviations are $10.77$ and $10.85$~MeV, respectively. Despite the similar overall widths, differences remain between the shapes of the calculated and measured distributions. The higher mass peak, stronger odd-even charge staggering, and differences in energy-distribution shape may stem from the limited three-dimensional collective space and from intrinsic excitations and dissipation omitted in the adiabatic approximation. The prescission collective kinetic energy and its fluctuations may also affect the TKE distribution.

Why does the TKE distribution remain broad even at a fixed mass division? For the most probable division, $108/144$, the measured TKE standard deviation is $8.84$~MeV~\cite{Gook2014}, and the calculated Coulomb-energy standard deviation is $8.22$~MeV. At these fixed masses, different ways of sharing the protons between the fragments lead to pairs with different charge products. Even for a given pair, the fragment shapes and separation at scission can vary. Both effects influence the interfragment Coulomb energy.

To distinguish these effects, we also fix the fragment charges by selecting $^{108}\mathrm{Mo}+{}^{144}\mathrm{Ba}$, which accounts for nearly two thirds of the yield at this mass division. The Coulomb-energy standard deviation decreases only from $8.22$ to $8.11$~MeV. Weighting all pairs at this mass division by their respective yields, we find that differences in mean Coulomb energy among pairs account for only $0.5\%$ of the total Coulomb-energy variance. Thus, at this mass division, the energy spread arises mainly from variations in the scission configurations that produce a given pair. We next focus on the $^{108}\mathrm{Mo}+{}^{144}\mathrm{Ba}$ channel to examine its formation and how fragment deformation affects its Coulomb energy.

\subsection{Microscopic origin of the dominant \texorpdfstring{$^{108}\mathrm{Mo}+{}^{144}\mathrm{Ba}$}{108Mo+144Ba} channel}
\label{sec:micro_story}

\begin{figure}[!tbp]
\centering
\includegraphics[width=\columnwidth]{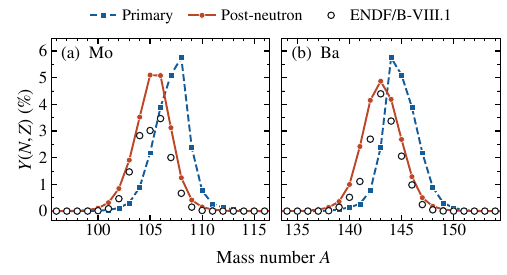}
\caption{\label{fig:chains}Calculated isotopic yields per 100 fissions for (a) Mo and (b) Ba before (dashed) and after (solid) prompt neutron emission, compared with evaluated ENDF/B-VIII.1 independent yields (open circles)~\cite{NNDCsfy,Nobre2026}.}
\end{figure}

To check how well the calculation describes the dominant channel, Fig.~\ref{fig:chains} shows the Mo ($Z=42$) and Ba ($Z=56$) isotopic yields before and after prompt neutron emission. Neutron evaporation shifts the calculated Mo peak from $^{108}$Mo to nearly equal yields at $^{105}$Mo and $^{106}$Mo, and moves the Ba peak from $^{144}$Ba to $^{143}$Ba. The resulting mean neutron numbers and overall shapes of both isotopic chains compare favorably with the evaluated ENDF/B-VIII.1 independent yields~\cite{NNDCsfy,Nobre2026}.

\begin{figure}[!b]
\centering
\includegraphics[width=.90\columnwidth]{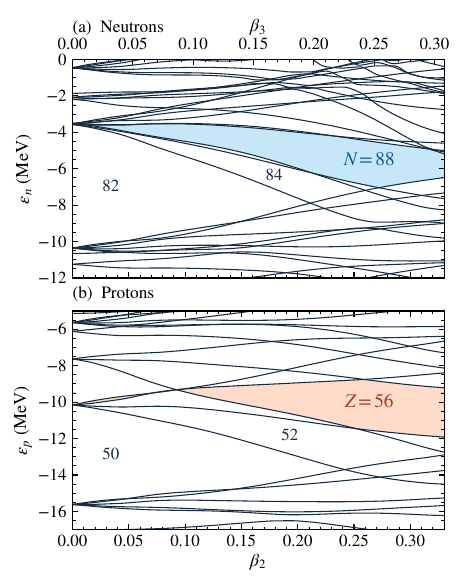}
\caption{\label{fig:ba}(a) Neutron and (b) proton single-particle energy levels of $^{144}$Ba calculated with PC-PK1 along a linear quadrupole-octupole path from the spherical shape through $(\beta_2,\beta_3)=(0.285,0.266)$. Shaded regions highlight the deformed shell gaps at $N=88$ and $Z=56$.}
\end{figure}

To understand why $^{108}\mathrm{Mo}+{}^{144}\mathrm{Ba}$ dominates the primary yields, we inspect the shell structure of the nascent heavy fragment. Averaging over all scission configurations populating this pair gives large quadrupole and octupole deformations for the heavy fragment, $\langle\beta_2^H\rangle=0.284$ and $\langle|\beta_3^H|\rangle=0.274$. Figure~\ref{fig:ba} shows the neutron and proton single-particle levels of isolated $^{144}$Ba along a linear quadrupole-octupole path passing near the mean nascent deformation, calculated with the same PC-PK1 functional and pairing interaction. As quadrupole and octupole deformations develop, the spherical shell closures at $N=82$ and $Z=50$ are quenched, while wide octupole-deformed shell gaps open simultaneously at $N=88$ and $Z=56$. These neutron and proton shell gaps reach $2.23$ and $2.73$~MeV, respectively, at $(\beta_2,\beta_3)=(0.285,0.266)$, near the mean nascent-fragment deformation. These gaps favor an octupole-deformed heavy fragment and may contribute to the enhanced yield near $^{144}$Ba, consistent with the octupole shell-stabilization mechanism of Scamps and Simenel~\cite{Scamps2018}.

To understand why the Coulomb-energy distribution of $^{108}\mathrm{Mo}+{}^{144}\mathrm{Ba}$ remains broad, we compare the deformations of the two fragments at scission. Larger quadrupole elongations of $^{108}$Mo generally correspond to lower Coulomb energies across the scission configurations that produce this pair. The dependence on the quadrupole deformation of the heavy fragment is weaker. The trend for the light fragment remains pronounced even at fixed reflection asymmetry $q_3=0.074$.

We further compare scission configurations in two energy windows, $179\leq E_C<181$~MeV and $195\leq E_C<197$~MeV. The mean quadrupole deformation $\langle\beta_2^H\rangle$ of $^{144}$Ba decreases from $0.32$ in the lower energy window to $0.23$ in the higher window, while $\langle|\beta_3^H|\rangle$ decreases from $0.31$ to $0.25$. The heavy fragment retains a pronounced pear shape in both windows. The mean quadrupole deformation $\langle\beta_2^L\rangle$ of $^{108}$Mo changes more markedly, from $1.00$ to $0.61$, consistent with the softness of neutron-rich light fragments at large deformations found in our study of Th isotopes~\cite{Chen2026Th}.

\begin{figure}[!ht]
\centering
\includegraphics[width=\columnwidth]{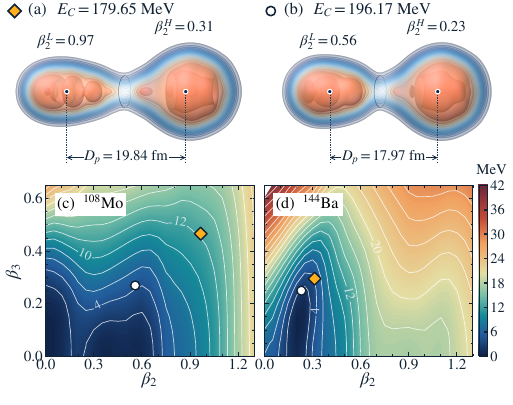}
\caption{\label{fig:scission}(a), (b) Nucleon densities at scission for $^{108}\mathrm{Mo}+{}^{144}\mathrm{Ba}$ at $q_3=0.074$, with $(q_2,q_4)=(2.58,-0.040)$ in (a) and $(2.30,-0.110)$ in (b); rings mark the neck planes and dots mark the charge centers. (c), (d) Potential energy surfaces of the isolated fragments relative to each minimum, with a contour interval of 2~MeV. Diamonds and white circles indicate the fragment shapes in (a) and (b), respectively.}
\end{figure}

Figures~\ref{fig:scission}(a) and \ref{fig:scission}(b) show two representative scission configurations with the same reflection asymmetry ($q_3=0.074$). From the elongated configuration in the low-energy window [Fig.~\ref{fig:scission}(a)] to the compact configuration in the high-energy window [Fig.~\ref{fig:scission}(b)], $\beta_2^H$ decreases from $0.31$ to $0.23$, while $^{144}$Ba retains a pronounced pear shape. The elongation of $^{108}$Mo changes more markedly, with $\beta_2^L$ decreasing from $0.97$ to $0.56$. The charge-center separation $D_p$ decreases from $19.84$ to $17.97$~fm, and the Coulomb energy increases by $16.5$~MeV. This comparison illustrates how the elongation of the light fragment can appreciably change the charge-center separation and hence the Coulomb energy even when both fragment masses and charges are fixed.

Figures~\ref{fig:scission}(c) and \ref{fig:scission}(d) show the potential energy surfaces of isolated $^{108}$Mo and $^{144}$Ba. Near the mean scission shapes in both energy windows, the energy curves at fixed octupole deformation have a smaller quadrupole curvature for $^{108}$Mo than for $^{144}$Ba. This is consistent with the larger variations in the elongation of the light fragment at scission.

\section{Summary}
\label{sec:summary}

We have performed a three-dimensional microscopic dynamical study of $^{252}$Cf spontaneous fission in Fourier shape coordinates by coupling multidimensional WKB tunneling to source-driven TDGCM+GOA evolution. Along the least-action tunneling path, $^{252}$Cf first elongates through a reflection-symmetric inner barrier and then develops reflection asymmetry across the outer barrier. Between the outer turning surface and scission, the mean reflection-asymmetry coordinate $\langle q_3\rangle$ changes only from $0.075$ to $0.071$, while the width $\sigma_{q_3}$ increases from $0.012$ to $0.020$ and $\sigma_{q_4}$ increases from $0.031$ to $0.054$. This wave-packet spreading in the asymmetric fission valley populates both a wide range of mass divisions and compact-to-elongated scission configurations. Using the resulting scission flux together with particle-number projection and projected proton densities, we calculate both the fragment yields and the scission Coulomb-energy distributions.

Further analysis shows that variations in mass division among different scission configurations, including elongation and neck differences at fixed $q_3$, determine the overall width of the primary light-fragment mass distribution. Particle-number fluctuations redistribute the yield of each configuration over neighboring masses and smooth out the artificial peak at $A_L=115$. Overall, the calculated primary mass peak position and width, odd-even charge staggering, and post-neutron Mo and Ba isotopic distributions constrained by measured neutron multiplicities agree well with the experimental and evaluated data.

The calculated scission Coulomb-energy distributions reproduce the separation between the mass-yield peak at $A_L=108$ and the mean-TKE peak at $A_L=118$, which lies near $A_L\approx 120$ in the experimental data. They also give an overall mean energy and standard deviation close to the measured TKE values. At the dominant $108/144$ mass division, differences in mean Coulomb energy among distinct charge pairs account for only $0.5\%$ of the Coulomb-energy variance. Thus, the energy fluctuations at fixed mass originate mainly from deformation variations within a single fragment pair rather than charge-division mixing.

Further analysis of the dominant channel $^{108}\mathrm{Mo}+{}^{144}\mathrm{Ba}$ shows that the heavy and light fragments play different roles. Octupole-deformed shell gaps at $N=88$ and $Z=56$ stabilize $^{144}$Ba, which keeps a pronounced octupole deformation with little shape change between low and high energies. The light fragment $^{108}$Mo is soft against quadrupole deformation and becomes much more elongated at lower energies. This elongation increases the charge-center separation and lowers the Coulomb repulsion. The remaining discrepancies in the mass-peak height, odd-even charge staggering, and shape of the mass-integrated energy distribution may be attributed to effects omitted in the present three-dimensional adiabatic framework. Future studies should include additional collective shape coordinates, intrinsic excitations and dissipation, and prescission collective kinetic energy and its fluctuations.

\begin{acknowledgments}
This work was supported by the National Natural Science Foundation of China (Grant No.~12375126), the Fundamental Research Funds for the Central Universities, and the National Key Laboratory of Nuclear Data Foundation (Contract No.~\mbox{JCKY2026201C158}).
\end{acknowledgments}

\end{document}